\newif\ifsingle

\ifsingle
\documentclass[12pt,draftclsnofoot, onecolumn]{IEEEtran}		
\else		
\documentclass[10pt,final, twocolumn]{IEEEtran}
\fi
\PassOptionsToPackage{gray}{xcolor}

\usepackage[noadjust]{cite}
\usepackage[T1]{fontenc}
\usepackage[latin9]{inputenc}
\usepackage{color}
\usepackage{amsmath}
\usepackage{amssymb}
\usepackage{balance}
\usepackage{graphicx}
\usepackage{textcomp}
\usepackage{multirow}
\usepackage{xcolor}
\usepackage{float}
\usepackage{booktabs}
\usepackage{capt-of}
\usepackage{stfloats}
\usepackage[bookmarks,hidelinks]{hyperref}
\usepackage{tikz}
\usepackage{adjustbox}
\usetikzlibrary{matrix}
\usetikzlibrary{arrows.meta, positioning, shapes.geometric, fit, calc, backgrounds, decorations.pathreplacing, intersections}
\usepackage[table]{xcolor}

\makeatletter
\tikzset{
  arrow/.style={-Stealth,thick},
  title/.style={font=\bfseries\footnotesize, align=left},
  box/.style={rounded corners, draw=black, very thick, fill=gray!6, inner sep=6pt, align=left},
  prompt/.style={rounded corners, draw=black!60, very thick, fill=gray!20, inner sep=6pt},
  card/.style={rounded corners=2pt, draw=black, fill=gray!15, inner sep=4pt, minimum width=5.6cm, align=left},
  sectionHidden/.style={draw=none, fill=none},
  dashedbox/.style={draw=black, very thick, dashed, rounded corners, inner sep=8pt, fill=none},
  cardgray/.style={rounded corners=2pt, draw=black, fill=gray!15, inner sep=4pt, minimum width=5.6cm, align=left},
  header/.style={draw=black, fill=gray!10, rounded corners, inner sep=4pt, font=\bfseries\footnotesize},
  dashedbox/.style={draw=black, very thick, dashed, rounded corners, inner sep=8pt, fill=gray!3},
  tablecell/.style={draw=black, fill=gray!15, minimum width=1.7cm, minimum height=0.7cm, align=center},
  tablehead/.style={draw=black, fill=gray!35, minimum width=1.7cm, minimum height=0.7cm, align=center, font=\bfseries},
  contentbox/.style={draw=black!35, dashed, rounded corners, inner sep=0pt, fill=gray!2},
  region/.style={draw=black, dashed, very thick, rounded corners,
                 inner sep=0pt, fill=gray!3, label distance=2.2mm},
  contentbox/.style={draw=black!35, dashed, rounded corners, inner sep=0pt, fill=gray!2},
  promptpill/.style={
    draw=black!90,
    rounded corners=8pt,  
    fill=gray!25,        
    line width=0.4pt,
    inner xsep=8pt, inner ysep=4pt,
    align=left, font=\itshape\footnotesize
  },
  s4a/cardbase/.style={rounded corners=10pt, draw=black!70, very thick,
                       align=left, inner xsep=8pt, inner ysep=6pt},
    s4a/inputtext/.style={
    font=\itshape\SIVTextSize\linespread{\SIVLineSpread}\selectfont,
    align=left
  },
  s4a/predtext/.style={font=\itshape\footnotesize, align=center},
  s4a/box/.style={draw=black!80, rounded corners=6pt, very thick,
                  fill=gray!10, minimum width=1.1cm, minimum height=1.1cm, align=center},
  s4a/arrow/.style={-Stealth, thick},
  s4b/cardbase/.style={
    rounded corners=10pt, draw=black!70, very thick,
    align=left, inner xsep=8pt, inner ysep=6pt
  },
  s4b/inputtext/.style={font=\itshape\scriptsize, align=left},
  s4b/box/.style={
    draw=black!80, rounded corners=6pt, very thick,
    fill=gray!10, minimum width=1.1cm, minimum height=1.1cm, align=center
  },
  s4b/arrow/.style={
    -{Stealth[length=1.1mm,width=1.2mm]},
    line width=\SBthin, draw=black, shorten >=2pt, shorten <=2pt
  },
  s4b/arrowBold/.style={
    -{Stealth[length=1.6mm,width=1.4mm]},
    line width=\SBbold, draw=red, shorten >=2pt, shorten <=2pt
  },
  s4b/pill/.style={
    rounded corners=12pt, draw=black!70, very thick,
    fill=gray!10, align=center, inner xsep=8pt, inner ysep=6pt,
    font=\itshape\footnotesize, minimum width=\SBpillW, minimum height=\SBpillH
  }
}

\ifsingle

\else

\fi

\definecolor{NewColor}{gray}{0}

\makeatother

\begin{document}
\raggedbottom
\title{LLM-Powered Intrusion Detection Systems for Unmanned Aerial Vehicles}
\author{Cong Chi Nguyen, Tuan-Cuong Vuong, Mai Xuan Trang, Huan Vu, Vu-Duc Ngo and Thien Van Luong
\thanks{Cong Chi Nguyen, Tuan-Cuong Vuong, Mai Xuan Trang are with A2I Lab, School of Computing, Phenikaa University, Hanoi, Vietnam (e-mail: \{cong.nguyenchi, cuong.vuongtuan, trang.maixuan\}@phenikaa-uni.edu.vn).}
\thanks{Thien Van Luong and Huan Vu are with Business AI Lab, Faculty of DS\&AI, College of Technology, National Economics University, Hanoi, Vietnam (e-mail: \{huanv, thienlv\}@neu.edu.vn).}

\thanks{
Vu-Duc Ngo is with MobiFone HighTech Center, MobiFone Corp., Hanoi, Vietnam (e-mail: duc.ngo@mobifone.vn).} 

\thanks{Corresponding author: Thien Van Luong (e-mail: thienlv@neu.edu.vn)}

}

\markboth{}{} 
\maketitle
\begin{abstract}
In recent years, many machine learning and deep learning based intrusion detection systems (IDS) for Unmanned Aerial Vehicle (UAV) networks have been proposed. However, most of these models require large labeled datasets to achieve high performance and struggle to adapt to unseen threats. To address these challenges, our research introduces a novel approach by an instruction-tuned large language model (LLM) for UAV intrusion detection. To the best of our knowledge, this represents the first application of parameter-efficient instruction-tuning for multi-class attack classification on the real-world UAV-ID dataset. To achieve this, we serialize tabular network traffic data, which includes denial-of-service, Replay, Evil Twin, and false data injection threats into descriptive text prompts. These prompts are used to instruction-tune LLM, creating a novel LLM-IDS framework. The resulting LLM-IDS system shows strong data efficiency, achieving an 84.54\% F1-score when fine-tuned on a limited training subset of 5,000 labeled samples drawn from the UAV-ID dataset. This performance significantly outperforms state-of-the-art (SOTA) machine learning-based baselines even when these baselines use twice the data. As such, our LLM-IDS establishes a new SOTA benchmark, highlighting the instruction-tuning paradigm for creating data-efficient IDS.
\end{abstract}


\section{Introduction}
\label{sec:intro}

Unmanned Aerial Vehicles (UAV) are now widely deployed in many fields due to their fast setup and flexible use \cite{al-turjman2020uavs}. They support surveillance, public safety, agriculture, medical services, and military missions for both civil and defense needs \cite{pajares2015overview}. As UAV systems become more sophisticated and pervasive, ensuring the security of their wireless communication links becomes increasingly critical. As the UAVs rely on wireless links, they face cyber attacks such as Replay, spoofing, and denial-of-service (DoS) \cite{condomines2019network}. This risk calls for reliable intrusion detection systems (IDS) for UAV networks.

In recent years, numerous machine learning-based datasets and intrusion detection techniques tailored for UAVs have been introduced \cite{ngo2023ml}. To achieve detection and classification of intrusions, such techniques utilize cyber or physical features derived from the available datasets \cite{dataset}. Herein, cyber features cover protocol, transmission time, and packet size for network traffic. Physical features include speed, direction, and angles from onboard sensors during flight operations. Most studies rely on simulated datasets or datasets unrelated to UAVs, as summarized in \cite{thien2025}. As illustrated in \cite{Naik2024}, public real UAV datasets remain scarce because collection and labeling are expensive. In this context, an actual dataset for UAV intrusion detection named UAV-ID is the first real dataset combining both cyber and physical features \cite{dataset}. On UAV-ID, cyber features outperform physical features, while fusing both feature types yields additional gains.

On the modeling side, many IDS use machine learning (ML) or deep learning (DL) but still have many limitations \cite{ngo2023ml}. ML models such as decision tree (DT) and random forest (RF) are fast but may fail to generalize to new attacks \cite{biermann2001comparison}. DL models can learn complex patterns but often require large labeled datasets or high computational complexity, which limits real-time use \cite{sharma2021ml}. Leveraging pre-training on massive corpora, Large Language Models (LLM)-based approaches can quickly transfer to new tasks and require only a small labeled dataset when using parameter-efficient fine-tuning (PEFT) \cite{xu2024llm}. To the best of our knowledge, although recent studies have explored LLMs in cybersecurity \cite{Ma2025} and UAV-related security contexts \cite{Piggott2024}, the effectiveness of instruction-tuning open-source LLMs on the real-world UAV-ID dataset for multi-class intrusion detection remains insufficiently investigated. Moreover, a thorough comparison between LLM and traditional ML/DL baselines in the context of UAV intrusion detection has been overlooked in the literature. This study is guided by two research questions. \textbf{RQ1}: Can serializing tabular UAV traffic features into semantic instructions enable an instruction-tuned LLM to learn discriminative patterns for effective intrusion detection? \textbf{RQ2}: Can fine-tuning an open-source LLM exploit its pre-trained generalization capability to achieve higher data efficiency than state-of-the-art (SOTA) models under limited labeled UAV intrusion data?

Building upon this research background, we propose a more efficient intrusion detection approach for UAV based on the real-world cyber UAV-ID dataset \cite{dataset}. Specifically, the main contributions of this study are outlined below.
\begin{itemize}
    \item We propose a novel IDS for UAV networks that, for the first time, operates effectively with limited labeled data. The novelty of this framework lies in transforming tabular data of network traffic into instruction-following textual prompts. Leveraging the generalization capabilities of LLM systems, we process tabular network features through a language model and perform intrusion classification through Low-Rank Adaptation (LoRA) refinement \cite{hu2022lora}.
    \item We evaluate our LLM-IDS on the real-world UAV-ID dataset, which contains Benign traffic and four UAV attack types, namely, DoS, Replay, Evil Twin, and FDI. Unlike prior works on UAV-ID \cite{dataset} that rely on traditional ML/DL models or feature engineering, we provide the first study of instruction-tuned LLMs for multi-class UAV intrusion detection.
    \item We benchmark the proposed LLM-IDS against recent SOTA UAV-ID methods under consistent experimental settings. The results show that, using only 5,000 labeled samples, our LLM-IDS outperforms baselines trained on multiple times more labeled data, demonstrating superior data efficiency when labeled UAV intrusion data are scarce and costly.
\end{itemize}

This paper is structured as follows: Section~\ref{sec:related_works} reviews related work on UAV intrusion datasets and detection methods. Section~\ref{sec:proposed_method} presents the proposed LLM-IDS framework. Section~\ref{sec:dataset_setup} describes the UAV-ID dataset and its preprocessing. Section~\ref{sec:exp} reports the experimental results and analysis. Finally, Section~\ref{sec:conclusion} concludes the paper and outlines future research directions.

\section{Related Work}
\label{sec:related_works}

This section first surveys existing UAV intrusion datasets, followed by a discussion on intrusion detection methods including both ML and DL approaches. Then, we highlight recent works on LLM for intrusion detection as well as relevant research gaps in this topic. 

\subsection{UAV Intrusion Datasets}
A range of existing datasets for UAV intrusion detection was summarized in \cite{thien2025}. In these datasets, cyber features typically include information related to Internet protocols such as MAC/IP addresses and packet sizes, while physical features capture flight telemetry such as speed, angles, and directions. Early research in this domain was often constrained by a reliance on general-purpose network security datasets, such as KDD-Cup-99 \cite{Tavallaee2009}, NSL-KDD \cite{LDhanabal2015ASO}, UNSW-NB15 \cite{MoustafaNB15}, InSDN \cite{ElsayedInSDN}, CICIDS-2017 \cite{Panigrahi2018}, and CSE-CIC-IDS2018 \cite{sharafaldin2018}. However, these datasets suffer from a critical limitation: they were not designed for UAV environments and thus lack the specific attack scenarios and physical context inherent to drone operations. Furthermore, many studies utilized simulated data, like the InSDN dataset \cite{ElsayedInSDN, sedjelmaci2017}, or were based on privately collected data that were not made public  \cite{KHAN2019105650, Agyapong2021, WHELAN2022}, which impeded reproducibility and comparative analysis across the research community. A primary shortcoming of these earlier datasets was the lack of cyber-physical feature fusion. By focusing on either cyber or physical features in isolation, they hindered the ability of detection models to identify sophisticated attacks that manifest across both domains, such as a cyber intrusion causing anomalous physical behavior.

To address these gaps, a new generation of datasets collected from actual UAVs has emerged. Initial advancements included the ALFA and UA datasets \cite{Whelan2020}, which provided real physical data but were limited to a binary "Benign" versus "malicious" classification. Similarly, the UAVIDS dataset \cite{Alipour2020} offered valuable insights into UAV operational modes such as hover and forward flight, but lacked explicit labels for cyber-attacks. The UAV-ID dataset \cite{dataset}, which is the focus of our study, represents a significant leap forward. It was specifically developed to overcome the limitations of its predecessors by providing a realistic, multi-faceted, and publicly available resource. Crucially, it is one of the few datasets that fuses both cyber and physical features and contains labeled data for multiple, distinct cyber-attack types executed on a real UAV. The original study demonstrated that the cyber features were particularly effective for high-performance intrusion detection \cite{dataset}. Given its realism, labeling, and success in enabling more robust research, we select the cyber portion of the UAV-ID dataset for this work.

\subsection{Intrusion Detection Methodologies}
The evolution of UAV datasets was paralleled by the development of diverse intrusion detection methodologies, primarily centered on traditional ML and DL. The literature included classical ML models such as Q-learning \cite{bouhamed2021} and RF \cite{Ihekoronye2022}, as well as advanced DL architectures such as LSTM \cite{han2023}, autoencoders, and CNN \cite{kou2022}. However, a significant body of this research was validated on generic or simulated datasets, which raises questions about their real-world applicability. A stark example of this mismatch is found in \cite{chinnasamy2025}, where a sophisticated intrusion detection system is evaluated on traditional enterprise network datasets (such as UNSW-NB15 and CIC-IDS2017) rather than UAV-specific environments. Even when applied to the UAV-ID dataset, research has so far focused on these traditional models. For instance, the original authors \cite{dataset} employed SHAP for feature selection, a direction later enhanced by an autoencoder-based feature extraction pipeline \cite{2024effective} and a method combining PCA with ensemble learning \cite{thien2025}. Furthermore, researchers actively tried to overcome the inherent data limitations of these traditional models, employing techniques such as Generative Adversarial Networks (GANs) for data augmentation against specific threats \cite{He2023} and Genetic Algorithms (GAs) for model optimization \cite{Cengiz2024}. Despite their documented success, these traditional ML/DL approaches share fundamental limitations. They typically require extensive labeled datasets for effective training \cite{Amer2024}. Critically, they encounter difficulties in generalizing to novel, zero-day attack patterns without costly and time-consuming retraining. This rigidity is particularly problematic in the dynamic threat landscape of UAV, where new adversarial techniques can emerge rapidly, a challenge highlighted by the performance degradation of TinyML models over time \cite{Zheng2024}.

To overcome these challenges of data dependency and adaptability, LLM emerged as a transformative model in the security field. By conceptualizing sequential data such as network traffic logs or API call sequences as a language modality, LLM can learn complex patterns, context, and semantic relationships that traditional models often miss \cite{xu2024llm}. Their efficacy has been demonstrated in various security domains, including SOTA performance in malware detection \cite{LIU2024}, software vulnerability analysis \cite{Omar2023}, and anomaly detection in telecom networks \cite{Maatouk2023}. Recent works have applied LLMs to network intrusion detection in general \cite{Ma2025}, and LLMs have also been explored in the broader UAV security context, such as chatbots for UAV protocol analysis \cite{Piggott2024}. Their potential for building a complete, data-driven IDS on real-world UAV traffic has not been fully investigated.

This review reveals a critical and timely research gap: First, although realistic UAV intrusion datasets are now available, existing studies on real-world UAV datasets such as UAV-ID~\cite{dataset} have mainly focused on traditional ML/DL models.  The effectiveness of LLM-based methods on such real-world UAV intrusion data remains insufficiently explored. Second, recent LLM-based studies have shown promise in cybersecurity \cite{Ma2025} and UAV-related security applications \cite{Piggott2024}. However, their use for tabular UAV intrusion detection remains limited. Particularly, it remains unclear whether an open-source LLM can be effectively instruction-tuned to classify multiple types of real UAV attacks from serialized cyber-traffic features. Third, there is still limited evidence on whether the generalization capability of LLM can help mitigate the scarcity of labeled UAV intrusion data.  This issue is important because collecting, processing, and labeling real UAV intrusion data are costly and time-consuming. To address these gaps, this study proposes an LLM-based IDS framework that transforms structured network traffic from the UAV-ID cyber dataset into an instruction-following textual format suitable for LLM fine-tuning. By fine-tuning an open-source LLM on this data, we investigate its potential to provide a more generalizable and data-efficient IDS for UAV networks, as will be detailed in Section~\ref{sec:proposed_method}.

\begin{figure*}[t] 
    \centering
    \includegraphics[width=\textwidth]{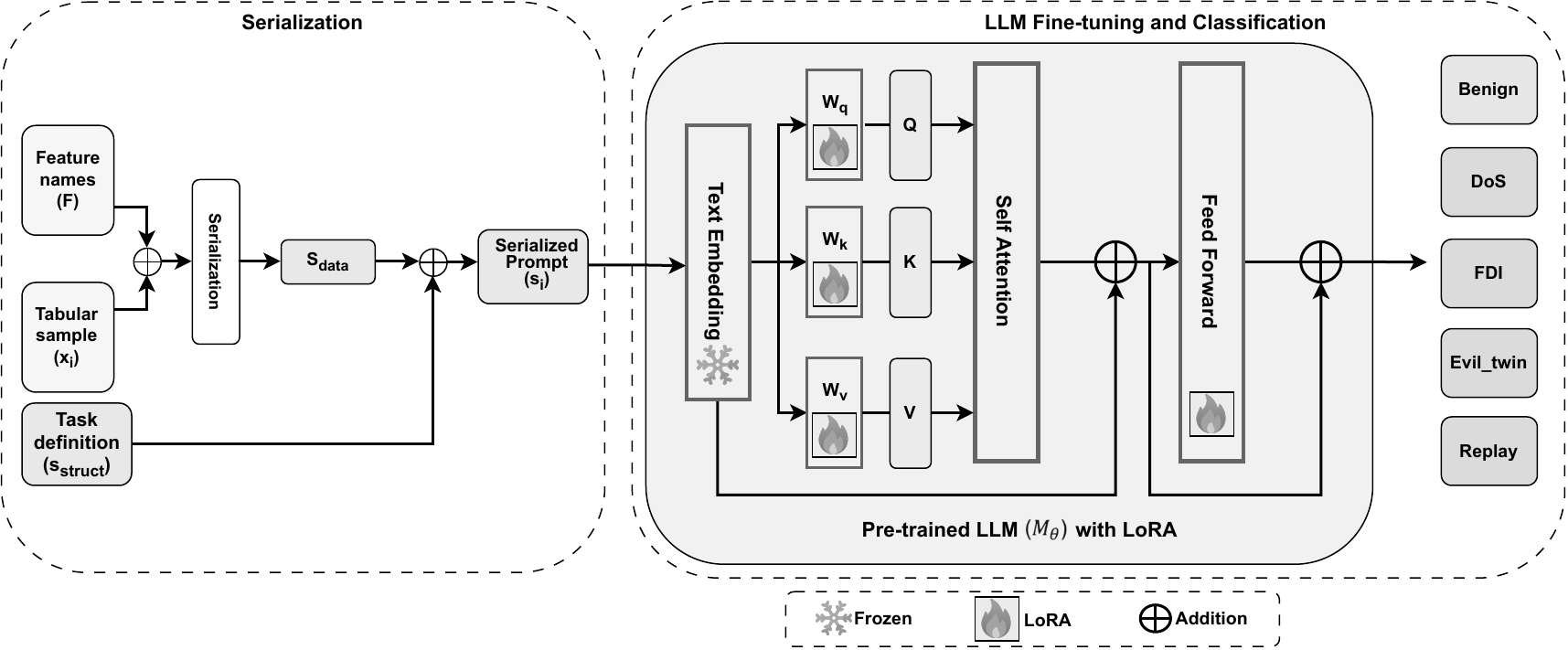}
    \caption{Overview of the proposed LLM-IDS framework, which consists of two phases: (1) Serialization; (2) LLM fine-tuning and Classification.}
    \label{fig:framework}
\end{figure*}

\section{Proposed Method}\label{sec:proposed_method}
This section details our novel LLM-based intrusion detection method for UAV. The approach fine-tunes the LLM by first converting tabular network data into a template instruction-based format. The complete workflow is illustrated in Fig.~\ref{fig:framework}.

\subsection{Problem Formalization}
\label{sec:problem_formalization}


Suppose we have a tabular intrusion detection dataset $D = \{(\mathbf{x}_i, y_i)\}_{i=1}^n$, where $n$ is the total number of network traffic samples. Each $\mathbf{x}_i$ is a $d$-dimensional feature vector, and $y_i \in C$ is its corresponding class label, where $C$ is the set of predefined classes (e.g., Benign and various attack types). We define the column names, or feature names, as $F = \{f_1, ..., f_d\}$, which are in the form of natural language strings such as "Protocol" and "Packet Size".  In this work, we employ an LLM as the classifier, which cannot process raw feature vectors. Consequently, the classification task must be reformulated as a text generation problem. Our objective is to define a serialization function that transforms each tabular pair $(\mathbf{x}_i, F)$ into a natural language prompt $s_i$, which is then used to fine-tune the LLM so that the fine-tuned LLM can provide the prediction $\hat{y}_i$ as close to the label $y_i$ as possible.

\subsection{Serialization of Tabular Data}
\label{sec:serialization}
To apply an LLM to this tabular classification task, the data must be transformed from its structured format into a natural-language prompt $s$. This process is known as the serialization of tabular data, as shown in Fig.~\ref{fig:framework}. Our methodology starts with a data preprocessing pipeline to ensure the quality and consistency of the input data. The specifics of this preprocessing pipeline will be detailed for an actual UAV-ID dataset in Section~\ref{sec:dataset_setup}. Based on such preprocessed data, we now define a serialization function which converts a feature vector $\mathbf{x}_i$ and its feature names $F$ into a structured instructional prompt.

\begin{figure}
    \centering
    \includegraphics[width=0.55\textwidth]{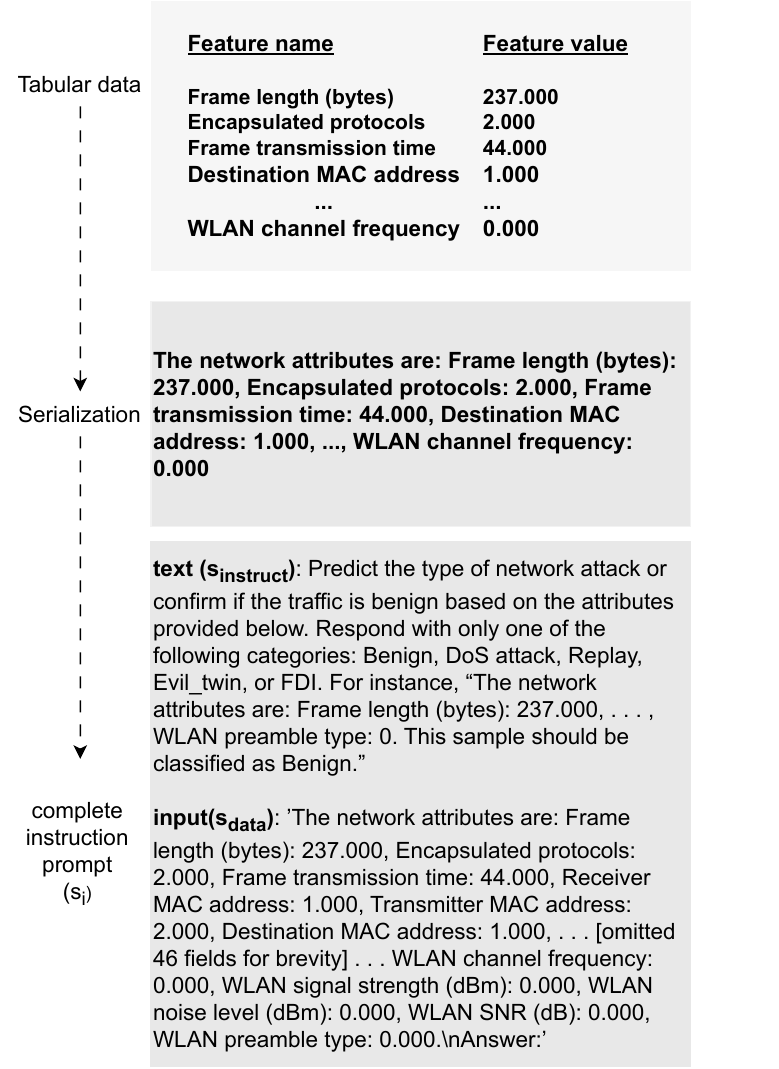}
    \caption{Illustration of the process for creating a prompt from the preprocessed tabular data. A complete instruction prompt has two primary components:
\textbf{text} and \textbf{input}. The \textbf{text} states the task; the \textbf{input} holds the serialized features for a sample. This example shows a zero-shot prompt; for one/few-shot, prepend completed examples before \texttt{For instance}.}
    \label{fig:example_prompt_structure}
\end{figure}

For each sample $\mathbf{x}_i$, the complete prompt $s_i$ is formed by concatenating a general instruction header ($s_{instruct}$) with its serialized data content ($s_{data}$). Formally, $s_i = s_{instruct} \oplus s_{data}$, where an example for this is provided in Fig.~\ref{fig:example_prompt_structure} that we will explain in the following.

\begin{itemize}
    \item \texttt{text} ($s_{instruct}$): A contextual header serving as the prompt $s_{instruct}$. It contains a clear task definition, specifies the valid output classes $C$, and optionally includes $k$ in-context learning examples $\{(\mathbf{x}_j, y_j)\}_{j=1}^k$ randomly sampled from the training set. The value of $k$ determines the prompting strategy (zero-shot, one-shot, or few-shot). 

    \item \texttt{input} ($s_{data}$): A serialized representation of the specific sample $\mathbf{x}_i$ is generated by concatenating the full descriptive name $f_j \in F$ with its corresponding value $x_{ij}$, i.e., the $j$-th element of $\mathbf{x}_i$, for $j=1, 2,..., d$.  This string concludes with a marker of (\texttt{\textbackslash nAnswer:}) to signal the model to begin its prediction.
\end{itemize}

Each complete prompt $s_i$ and its ground-truth label $y_i$ are packaged into a conversational JSON format suitable for fine-tuning. This format consists of a two-turn dialogue: a \texttt{human} turn containing $s_i$ and an \texttt{assistant} turn containing only the correct label $y_i$.

\subsection{LLM Fine-tuning and Classification}
\label{sec:finetuning_formal}


Let $M$ represent the foundation LLM with its pre-trained parameters $\theta$.  We employ a LoRA technique \cite{hu2022lora} to fine-tune the LLM using the instructional prompt $s_i$ designed in the previous subsection. Particularly, LoRA freezes the original parameters $\theta$ and introduces a small set of trainable, low-rank parameters, denoted as $\phi$.

As depicted in the LLM fine-tuning phase of Fig.~\ref{fig:framework}, LoRA freezes the pre-trained model weights and injects trainable rank decomposition matrices into each layer of the Transformer architecture. Formally, consider a pre-trained weight matrix $W_0 \in \mathbb{R}^{d_{\text{out}} \times d_{\text{in}}}$ within the model. LoRA constrains the weight update $\Delta W$ by representing it as the product of two low-rank matrices $B \in \mathbb{R}^{d_{\text{out}} \times r}$ and $A \in \mathbb{R}^{r \times d_{\text{in}}}$, where the rank $r \ll \min(d_{\text{out}}, d_{\text{in}})$. Consequently, the forward pass for a layer input vector $z \in \mathbb{R}^{d_{\text{in}}}$ is modified from $h = W_0 z$ to:

\begin{equation}
\label{eq:lora_forward}
h = W_0 z + \Delta W z = W_0 z + \frac{\alpha}{r} B A z,
\end{equation}
where $\alpha$ is a constant scaling factor used to stabilize training. Regarding initialization, $A$ is initialized with a random Gaussian distribution, while $B$ is initialized to zero, ensuring that $\Delta W = 0$ at the start of training. This guarantees that the fine-tuning process begins exactly with the pre-trained model's behavior. In this framework, $W_0$ remains frozen. The learnable parameters are exclusively contained within the set $\phi = \{A, B\}$ across all adapted modules. This reduces the number of trainable parameters by several orders of magnitude compared to full fine-tuning.

Let $D_{train} = \{(s_i, y_i)\}_{i=1}^{|D_{train}|}$ be our instruction-formatted training set, where $s_i$ is the complete serialized prompt (derived from $\mathbf{x}_i$, $F$, and $s_{instruct}$ as defined in Section~\ref{sec:serialization}) and $y_i$ is the corresponding ground-truth label token sequence.

The fine-tuning objective is to find the optimal set of parameters $\phi^*$ that minimizes the auto-regressive cross-entropy loss across the training set \cite{shannon1948}. This objective function, $L(\phi)$, is defined as:

\begin{equation}
\label{eq:loss}
L(\phi) = \sum_{(s_i, y_i) \in D_{train}} -\log P(y_i | s_i; \theta, \phi),
\end{equation}
where $P(y_i | s_i; \theta, \phi)$ is the conditional probability of the model generating the correct token sequence $y_i$ given the input prompt $s_i$, using the frozen pre-trained parameters $\theta$ and the trainable LoRA parameters $\phi$ \cite{hu2022lora}. The optimization process seeks to find:

\begin{equation}
\label{eq:optimize}
\phi^* = \arg \min_{\phi} L(\phi),
\end{equation}
which is then used for making the prediction in the test set.

During the classification phase in Fig.~\ref{fig:framework}, the fine-tuned model, $M_{\phi^*}$, hereafter the LLM-IDS framework, acts as a classifier. For an unseen test sample $\mathbf{x}_{test}$, we first generate its corresponding prompt $s_{test}$ using the same serialization function. The prediction is obtained by finding the most probable token sequence:

\begin{equation}
\label{eq:inference}
\hat{y} = \arg \max_{y \in C} P(y | s_{test}; \theta, \phi^*),
\end{equation}
which is then compared against the ground-truth label $y_{test}$ to evaluate the model's performance, as detailed in Section~\ref{sec:exp}.

\section{UAV-ID Dataset Description}
\label{sec:dataset_setup}

This section details the UAV dataset used in our study, covering the description of the original dataset and the data preparation process for our experiments.

\begin{table}[h!]
\centering
\caption{The statistics of the original cyber UAV Dataset}
\label{tab:statistics}
\begin{tabular}{|l|c|c|c|}
\hline
\textbf{Class} & \textbf{Samples} & \textbf{Original features} & \textbf{Rate (\%)} \\
\hline\hline
Benign & 9425 & 37 & 22.3\% \\
\hline
DoS & 11671 & 37 & 27.6\% \\
\hline
Replay & 12006 & 37 & 28.4\% \\
\hline
Evil Twin & 5683 & 34 & 13.5\% \\
\hline
FDI & 3473 & 34 & 8.2\% \\
\hline
\end{tabular}
\end{table}

\subsection{Original Dataset}
\label{ssec:original_dataset}
The dataset utilized in this study is the UAV-ID dataset \cite{dataset}. The UAV-ID dataset is publicly accessible through the original authors' GitHub repository\footnote{{\url{github.com/uamughal/UAVs-Dataset-Under-Normal-and-Cyberattacks}}} and IEEE DataPort\footnote{{\url{doi.org/10.21227/6f22-py65}}}, which facilitates reproducibility and fair comparison with future UAV intrusion detection studies. Unlike most existing datasets which often rely on simulations, it is a real-world dataset. This resource was compiled from experiments under both Benign operational conditions and four distinct attack scenarios. These attacks include DoS, Replay, Evil Twin, and FDI. Specifically, the DoS attack is executed by sending a spoofed de-authentication frame to disrupt the UAV's connection with its controller. The Replay attack involves re-transmitting previously captured commands to seize unauthorized control of the UAV. In the Evil Twin scenario, an attacker clones the legitimate Service Set Identifier to establish a rogue access point for data interception and manipulation. Finally, the FDI attack compromises the UAV operational integrity by introducing manipulated vectors that distort control signals and sensor measurements, leading to erratic flight patterns and, consequently, potential mission failure. The original authors of \cite{dataset} captured data from both cyber and physical domains. The cyber data consists of network features such as communication protocols, MAC/IP addresses, and port numbers. The physical data includes UAV status indicators such as speed, temperature, and orientation angles. In alignment with findings from the original study that demonstrated the higher efficacy of cyber data for intrusion detection, this work exclusively utilizes the cyber dataset.

\subsection{Data Pre-processing}
\label{ssec:data_prep}

As noted in Section \ref{ssec:original_dataset}, a key challenge of the original dataset~\cite{dataset} is that different attack scenarios are represented by heterogeneous feature spaces. As documented in~\cite{thien2025}, the original dataset is organized into two heterogeneous feature groups. The first feature group corresponds to the Benign, DoS, and Replay scenarios, which are described by the same 37 input features, while the second feature group corresponds to the Evil Twin and FDI attacks, which are described by the same 34 input features. To obtain a consistent input representation for all attack classes, we use only the intersection of input features that are commonly available in both feature groups. This process results in a unified feature space of 14 common input features shared by all five classes, namely Benign, DoS, Replay, Evil Twin, and FDI. From these 14 common features, we further remove non-informative identifier and metadata fields that do not affect the detection performance, such as timestamp\_c, frame.number, and wlan.bssid, which leaves a final set of 11 input features used for training and evaluation.

A complete statistical breakdown of the original dataset, confirming a total of 42,258 samples before cleaning, is provided in Table~\ref{tab:statistics}. It is important to differentiate between the total dataset size and the training subsets used in our experiments. The value of 42,258 refers to the total number of samples in the original cyber UAV-ID dataset before the final cleaning and validation process, not to the number of samples used to fine-tune the proposed LLM-IDS. Prior to its use in our experiments, we conduct a final data cleaning and validation process. This involves identifying and removing duplicate samples. Furthermore, we address instances of label conflict, where identical feature vectors are associated with different attack labels. These ambiguous samples are also removed. As a consequence, the final dataset used for training and evaluation is ensured to be of high quality and consistency.

From the cleaned dataset, we construct several experimental subsets to evaluate model performance under different data-availability settings. To meet the input requirements of each model category, we prepare the data in two formats.

\begin{itemize}
    \item \textbf{Tabular Format}: The data is maintained in its original tabular structure, intended for training and evaluating the traditional ML/DL models.
    \item \textbf{Textual Format}: The tabular data is converted into text sequences using a predefined instruction-following template. This format is specifically designed for fine-tuning and evaluating the LLM.
\end{itemize}

From these formats, we construct the following subsets for our experiments:
\begin{enumerate}
    \item For ML/DL models (Tabular Format):
    \begin{itemize}
        \item Training Set 1 (Train-5K): A limited training subset of 5,000 labeled samples.
        \item Training Set 2 (Train-10K): A larger labeled training subset of 10,000 samples, which includes all samples from Train-5K.
        \item Testing Set (Test-10K): A dedicated set of 10,000 samples for evaluation.
        \item Full training setting (Train-Full): The full training set comprises all samples in the cleaned dataset of 32,258 samples, excluding the samples from Test-10K.
    \end{itemize}
    \item For the LLM (Textual Format):
    \begin{itemize}
        \item Training Set: The textual version of Train-5K, consisting of the same 5,000 labeled samples converted into instruction-formatted prompts for LLM fine-tuning.
        \item Testing Set: The textual version of Test-10K, consisting of the same 10,000 evaluation samples converted into instruction-formatted prompts.
    \end{itemize}
\end{enumerate}

This setup is designed to answer the two research questions in Section~I. The key idea is to fine-tune LLM-IDS on Train-5K, a small labeled subset of only 5,000 samples, instead of the full dataset. This leads to two comparisons. For \textbf{RQ1}, we compare LLM-IDS with the ML/DL baselines trained on the same amount of data. For \textbf{RQ2}, we compare LLM-IDS trained on Train-5K with the baselines trained on twice or more data.

To ensure a fair and direct comparison, the samples within the corresponding training and testing sets across both formats are identical. For instance, the 5,000 samples in the Textual Format training set are the same as those in the Tabular Format Train-5K set. We maintain a consistent label distribution across all subsets, preserving the original dataset's proportions. As a result, our experimental setup enables a balanced and robust evaluation across all models.

\section{Experiments and Results}
\label{sec:exp}
This section validates the effectiveness of our LLM-IDS in comparison with baselines. We first present the experimental setup, which includes the fine-tuning parameters for LLM-IDS, the selected baselines, and the performance metrics. We then conduct a thorough performance analysis, comparing our approach against baselines. We note that the highest performance for each column of the comparison table is highlighted in \textbf{bold}, while the second-highest is \underline{underlined}. The section concludes with a discussion of the key findings and the implications of applying LLM to the security domain.

\begin{figure}
    \centering
    \includegraphics[width=0.99\linewidth]{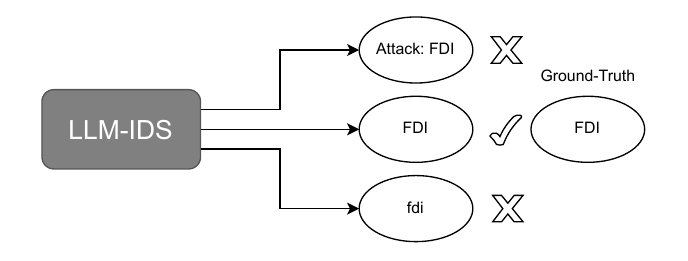}
    \caption{A prediction is considered correct only if it is textually identical to the ground-truth label.}
    \label{fig:true}
\end{figure}

\subsection{Implementation Settings}
\label{sec:Implementation_Settings}
\subsubsection{Performance Metrics}
To evaluate the effectiveness of our proposed model and the baselines, we employ four standard classification metrics: Accuracy, Precision, Recall, and F1-score. These metrics are derived from the number of True Positives (TP), True Negatives (TN), False Positives (FP), and False Negatives (FN) generated from predictions on the test set. As illustrated in Fig.~\ref{fig:true}, a prediction is True only if the generated output exactly matches the ground-truth label textually.
Accuracy measures the proportion of all instances that are correctly classified, given by:

\begin{equation}
    \text{Accuracy} = \frac{TP+TN}{TP+TN+FP+FN}.
\end{equation}
Precision indicates the ability of the classifier not to label a negative sample as positive. It is the ratio of true positives to the total number of samples predicted as positive:
\begin{equation}
     \text{Precision} = \frac{TP}{TP+FP}.
\end{equation} 
Recall reflects the classifier's ability to identify all positive samples over the total number of actual positive samples:
\begin{equation}
    \text{Recall} = \frac{TP}{TP+FN}.
\end{equation}
We select the F1-score as the primary metric for comparison, as it is the harmonic mean of Precision and Recall, providing a single score that balances both concerns, which is particularly useful for imbalanced datasets:
\begin{equation}
    \text{F1-score} = 2 \times \frac{\text{Precision} \times \text{Recall}}{\text{Precision} + \text{Recall}}.
\end{equation}
For our multi-class classification task, all metrics are reported as macro-averaged percentages over classes.

\subsubsection{LLM Parameter Setting}
We consider several LLM models such as DeepSeek-R1 7B \cite{deepseek}, 
Llama-2-7b-chat-hf \cite{llama2}, Mistral-7B-Instruct \cite{yong2023mistral7bparameter}, GPT-4o-mini \cite{openai2024gpt4}, Gemma-7b-it \cite{gemma2}, and Qwen2.5-7B-Instruct \cite{qwen} (see Table \ref{tab:pretrained_comparison}). The training was implemented using PyTorch, Transformers, and the PEFT library. We employed DeepSpeed\footnote{\url{https://www.deepspeed.ai}} with ZeRO Stage 2 and trained with mixed precision (FP16) without quantization.

For fine-tuning, we targeted all linear modules in the attention and MLP layers, including query, key, value, output, gate, up, and down projections, which correspond to the pre-trained weights $W_0$ depicted in phase 2 of Fig.~\ref{fig:framework}. We set the LoRA rank to $r=16$, alpha to $\alpha=32$, and dropout to $0.05$. We set the maximum sequence length during LoRA fine-tuning to 2{,}048 tokens. The input prompts were structured using a custom template as shown in Fig.~\ref{fig:example_prompt_structure}. The model was trained to generate the specific class labels by minimizing the cross-entropy loss \cite{shannon1948}. We fixed the training duration to 5 epochs with a learning rate of $3\text{e-}4$ and a cosine scheduler (warmup ratio of 0.01). We used the AdamW optimizer with a weight decay of $1\text{e-}5$ \cite{loshchilov2019}. The effective batch size was set to 6.

\subsubsection{Selected Baselines}

Our evaluation strategy is designed to demonstrate the effectiveness of the proposed LLM-IDS framework against a robust baseline suite consisting of ML, DL, and SOTA algorithms, specifically the PCA-based ensemble method (PCA + Ensemble) \cite{thien2025}, feature selection-based ensemble approaches (FS + Ensemble) \cite{dataset}, and the Autoencoder-based Feature Extraction method (Autoencoder) \cite{2024effective}. To establish a robust set of baselines, we select a diverse range of traditional ML and DL classifiers, implemented via the Scikit-learn\footnote{\url{https://scikit-learn.org}} and Keras\footnote{\url{https://keras.io}} libraries. The resulting optimal hyperparameter configurations for all baseline models are detailed in Table~\ref{tab:tuned_hyperparameters_tall}. Based on our data preparation provided in Subsection~\ref{ssec:data_prep}, we proceed through the three following scenarios: 
\begin{itemize}
    \item First, we conduct a direct comparison where all models are trained on the Train-5K subset and evaluated on the common Test-10K set (see Table~\ref{tab:evaluation_results_5k}).
    \item Next, we benchmark our LLM-IDS framework still trained on Train-5K against baselines trained on the larger Train-10K dataset, with all evaluations consistently performed on the Test-10K set (see Table~\ref{tab:evaluation_results_10k}).
    \item Finally, we compare the LLM-IDS fine-tuned on Train-5K with baselines trained on the complete Train-Full dataset, with all models evaluated on the full test set to demonstrate superior generalization (see Table~\ref{tab:sota_comparison}).
\end{itemize}

\begin{table}[!t]
\centering
\caption{Optimal hyperparameters selected for baseline models}
\renewcommand{\arraystretch}{1.3}
\begin{tabular}{|l|p{5.0cm}|} 
\hline
\textbf{Model} & \textbf{Optimized hyperparameters} \\
\hline \hline
DT \cite{breiman1984} &
    \texttt{max\_depth=20} \newline 
    \texttt{class\_weight='balanced'} \\
\hline
RF \cite{breiman2001} & 
    \texttt{n\_estimators=500} \newline 
    \texttt{max\_depth=20} \newline 
    \texttt{min\_samples\_split=5} \newline 
    \texttt{max\_features=0.7} \\
\hline
LightGBM \cite{ke2017lightgbm} & 
    \texttt{verbose=-1} \newline
    \texttt{num\_leaves=24} \\
\hline
XGBoost \cite{chen2016xgboost} & 
    \texttt{eval\_metric='mlogloss'} \newline
    \texttt{max\_depth=7} \\
\hline
CNN \cite{lecun1998gradient} & 
     \texttt{Conv1D(32, kernel\_size=1)} \newline
    \texttt{AdamW(lr=1e-4, w\_decay=1e-6)} \\
\hline
\end{tabular}
\label{tab:tuned_hyperparameters_tall}
\end{table}

All experiments were conducted on a single workstation equipped with an NVIDIA Quadro RTX 8000 GPU with 48~GB of memory. Unless otherwise stated, both the proposed LLM-IDS and all baseline models were trained and evaluated under this same hardware configuration to ensure a fair comparison of detection performance and inference cost.

\subsection{Experiment Results}
\label{sec:Experiment_Results}

%
%
%
%

\begin{table}[htbp]
\centering
\caption{Performance comparison of pretrained models}
\renewcommand{\arraystretch}{1.2}
\begin{tabular}{|l|c|c|c|c|}
\hline
\textbf{Model} & \textbf{Accuracy} & \textbf{Precision} & \textbf{Recall} & \textbf{F1-score} \\
\hline \hline
DeepSeek-R1 7B        & 21.17 & 12.14 & 18.57 & 9.18 \\
\hline
Llama-2-7b-chat-hf    & 21.31 & \underline{20.93} & \underline{21.58} & \underline{15.94} \\
\hline
Mistral-7B-Instruct   & 22.02 & 4.47 & 19.73 & 7.29 \\
\hline
GPT-4o-mini           & \textbf{41.00} & \textbf{28.51} & \textbf{42.99} & \textbf{31.68} \\
\hline
Gemma-7b-it           & \underline{22.35} & 4.59 & 20.04 & 7.36 \\
\hline
Qwen2.5-7B-Instruct   & 19.84 & 8.17 & 16.24 & 10.63 \\
\hline
\end{tabular}
\label{tab:pretrained_comparison}
\end{table}

First, to determine the most suitable base model for our fine-tuning framework, we evaluate the performance of various LLMs. The comparative results are presented in Table \ref{tab:pretrained_comparison}. We maintain a consistent parameter scale of approximately 7B for most open-source models. As shown, GPT-4o-mini achieves the highest performance across all metrics, with an F1-score of 31.68\% and Accuracy of 41.00\%. However, despite its superior performance, GPT-4o-mini is a closed-source model, limiting its deployment in resource-constrained UAV environments, raising privacy concerns regarding sensitive network data, and high cost. Among the open-source alternatives, Llama-2 is the most promising candidate. It secures the best performance in open-source metrics, achieving a Precision of 20.93\% and an F1-score of 15.94\%, outperforming other models such as Mistral, Gemma, and Qwen, which yield around an F1-score of 7-10\%. One possible explanation is that Llama-2's pre-training corpus may contain a richer distribution of data related to network security or technical protocols, enabling it to recognize UAV attack patterns better than its counterparts.

%
%
%
%

\begin{table}[ht]
\caption{Ablation on the number of demonstrations used in instruction-data generation}
\centering
\renewcommand{\arraystretch}{1.2}
\begin{tabular}{|c|c|c|c|c|}
\hline
\textbf{Prompt Strategy} & \textbf{Accuracy} & \textbf{Precision} & \textbf{Recall} & \textbf{F1-score} \\ \hline \hline
Zero-shot   & \underline{81.64} & \underline{81.86} & \underline{85.26} & \underline{83.47} \\ \hline
\textbf{One-shot} & \textbf{82.68} & \textbf{82.90} & \textbf{86.35} & \textbf{84.54} \\ \hline
Two-shot    & 70.76 & 72.87 & 71.64 & 71.93 \\ \hline
Three-shot  & 70.75 & 72.58 & 71.19 & 71.92 \\ \hline
\end{tabular}
\label{tab:llm_ids_zero_few_shot}
\end{table}

Secondly, we determine the optimal prompt configuration for our fine-tuning process for Llama-2. We ablate the number of demonstration examples used in the prompt template for instruction-tuning data generation: zero-shot, one-shot, two-shot and three-shot. The results of this ablation study are presented in Table~\ref{tab:llm_ids_zero_few_shot}. As shown in the table, the one-shot strategy yields the highest performance across all metrics. Additionally, increasing the number of examples to two or three shots results in a degradation in performance. This degradation is caused by the 2{,}048-token limit used during fine-tuning. As shown in Table~\ref{tab:token_count_appendix} of Appendix~\ref{app:token_counts}, the two-shot and three-shot prompts (2{,}701 and 3{,}627 tokens) exceed this limit and are truncated, losing part of the input. We select the one-shot prompting strategy for all subsequent comparisons against baseline methods.


%
%

\begin{table}[ht]
\caption{Performance comparison between our one-shot LLM-IDS and baselines trained on Train-5K}
\centering
\renewcommand{\arraystretch}{1.2}
\begin{tabular}{|c|c|c|c|c|}
\hline
\textbf{Models} & \textbf{Accuracy} & \textbf{Precision} & \textbf{Recall} & \textbf{F1-score} \\ \hline \hline
CNN & 59.93 & 70.97 & 59.29 & 56.59 \\ \hline
DT & 64.80 & 71.81 & 72.56 & 72.04 \\ \hline
Autoencoder \cite{2024effective} & 67.56 & 74.07 & 74.62 & 74.25 \\ \hline
XGBoost & 69.35 & 75.23 & 76.34 & 75.35 \\ \hline
LightGBM & 69.79 & 75.55 & 76.67 & 75.74 \\ \hline
RF & 66.33 & 72.99 & 73.94 & 73.36 \\ \hline
FS + Ensemble \cite{dataset} & 70.62 & 76.11 & 77.40 & 76.29 \\ \hline
PCA + Ensemble \cite{thien2025} & \underline{70.88} & \underline{76.42} & \underline{77.58} & \underline{76.37} \\ \hline
\textbf{Our LLM-IDS} & \textbf{82.68} & \textbf{82.90} & \textbf{86.35} & \textbf{84.54} \\ \hline
\end{tabular}
\label{tab:evaluation_results_5k}
\end{table}

Table \ref{tab:evaluation_results_5k} shows the direct comparison between the proposed LLM-IDS and the baselines when all models are trained on Train-5K, the same 5,000-sample labeled training subset. It is shown in Table \ref{tab:evaluation_results_5k} that the proposed instruction-tuned method outperforms all baselines in all performance metrics by a large margin. For instance, our proposed scheme achieves an F1-score of 84.54\% and an Accuracy of 82.68\%, which are much higher than the corresponding second-best performance metrics recorded by the PCA + Ensemble model (76.37\% F1-score and 70.88\% Accuracy). Consequently, our LLM-IDS  significantly outperforms the strongest baseline, resulting in a performance gap of 8.17\% in F1-score and 11.80\% in Accuracy. More interestingly, even established SOTA methods such as Autoencoder and FS + Ensemble are still much worse than the proposed LLM-IDS on this dataset. This observation indicates that our LLM-IDS is much more effective in detecting intrusions than traditional and ensemble learning models, specifically when training data is limited.

%
%

\begin{table}[t!]
\caption{Performance comparison between our one-shot LLM-IDS and baselines trained on Train-10K}
\centering
\renewcommand{\arraystretch}{1.2}
\begin{tabular}{|c|c|c|c|c|}
\hline
\textbf{Models} & \textbf{Accuracy} & \textbf{Precision} & \textbf{Recall} & \textbf{F1-score} \\ \hline \hline
CNN & 60.13 & 70.02 & 59.64 & 57.00 \\ \hline
DT & 66.49 & 73.32 & 74.02 & 73.52 \\ \hline
Autoencoder \cite{2024effective} & 67.65 & 74.21 & 74.81 & 74.39 \\ \hline
XGBoost & 72.42 & 77.72 & 78.59 & 77.71 \\ \hline
LightGBM & 72.53 & 77.87 & 78.72 & 77.79 \\ \hline
RF & 67.87 & 74.29 & 75.11 & 74.60 \\ \hline
FS + Ensemble \cite{dataset} & 72.57 & 78.08 & 78.75 & 77.75 \\ \hline
PCA + Ensemble \cite{thien2025} & \underline{72.87} & \underline{78.38} & \underline{79.01} & \underline{77.90} \\ \hline
\textbf{Our LLM-IDS} & \textbf{82.68} & \textbf{82.90} & \textbf{86.35} & \textbf{84.54} \\ \hline
\end{tabular}
\label{tab:evaluation_results_10k}
\end{table}

%
%

\begin{table}[t!]
\centering
\caption{Performance Comparison between our one-shot LLM-IDS and baselines trained on Train-Full}
\renewcommand{\arraystretch}{1.2}
\begin{tabular}{|c|c|c|c|c|}
\hline
\textbf{Method} & \textbf{Accuracy} & \textbf{Precision} & \textbf{Recall} & \textbf{F1-score} \\
\hline \hline
CNN & 59.93 & 71.28 & 59.31 & 57.11 \\ \hline
DT & 66.54 & 73.47 & 74.20 & 73.48 \\ \hline
Autoencoder \cite{2024effective} & 67.98 & 74.38 & 75.26 & 74.38 \\ \hline
XGBoost & 73.45 & 78.63 & 79.45 & 78.48 \\ \hline
LightGBM & 73.21 & 78.48 & 79.30 & 78.22 \\ \hline
RF & 67.71 & 74.23 & 75.12 & 74.56 \\ \hline
FS + Ensemble \cite{dataset} & \underline{77.73} & \underline{81.95} & \underline{82.50} & \underline{81.84} \\ \hline
PCA + Ensemble \cite{thien2025} & 77.58 & 81.66 & 82.38 & 81.75 \\ \hline
\textbf{Our LLM-IDS} & \textbf{82.68} & \textbf{82.90} & \textbf{86.35} & \textbf{84.54} \\ \hline
\end{tabular}
\label{tab:sota_comparison}
\end{table}

Next, Table~\ref{tab:evaluation_results_10k} compares our LLM-IDS fine-tuned on Train-5K with baselines trained on Train-10K, a larger 10,000-sample labeled training subset. Despite the baselines benefiting from a 100\% increase in training data, the LLM-IDS framework maintains higher detection metrics. Specifically, while the PCA + Ensemble model improves its F1-score to 77.90\% with the additional data, it remains 6.64\% lower than our LLM-IDS. This comparison indicates that the proposed instruction-tuned framework achieves higher classification performance while requiring fewer labeled training samples than standard supervised learning approaches.

In the final experimental scenario detailed in Table \ref{tab:sota_comparison}, we observe that the LLM-IDS framework achieves metrics that are much higher than the corresponding outcomes of all baselines, even when the baselines benefit from the significantly larger Train-Full dataset. While SOTA methods such as PCA + Ensemble \cite{thien2025} benefit from the full data to reach an F1-score of 81.75\%, they still fall short of our LLM-IDS, which is 84.54\% F1-score. This represents a performance gap of 2.79\% in F1-score and 5.10\% in accuracy in favor of our method. Additionally, our LLM-IDS is superior to the Autoencoder method \cite{2024effective}, exceeding its F1-score of 74.38\% by a margin of 10.16\%. Our method also surpasses the strongest baseline, the FS + Ensemble approach \cite{dataset}, by 2.70\% in F1-score.

\subsection{Additional Analysis}

%
%

\begin{table}[ht]
\caption{Additional results under the union feature-space setting on Train-5K}
\centering
\renewcommand{\arraystretch}{1.2}
\begin{tabular}{|c|c|c|c|c|}
\hline
\textbf{Models} & \textbf{Accuracy} & \textbf{Precision} & \textbf{Recall} & \textbf{F1-score} \\ \hline \hline
CNN & 71.34 & 77.69 & 79.43 & 77.73 \\ \hline
DT & 70.90 & 78.34 & 78.36 & 78.33 \\ \hline
Autoencoder~\cite{2024effective} & 70.76 & 78.33 & 78.22 & 78.25 \\ \hline
XGBoost & 75.42 & 81.19 & 82.15 & 81.41 \\ \hline
LightGBM & \underline{75.88} & 81.58 & 82.47 & 81.81 \\ \hline
RF & 73.46 & 79.89 & 80.46 & 80.06 \\ \hline
FS + Ensemble~\cite{dataset} & 71.28 & 80.92 & 79.47 & 75.74 \\ \hline
PCA + Ensemble~\cite{thien2025} & 74.86 & 81.51 & 81.89 & 80.15 \\ \hline
Group-wise & 74.65 & \underline{82.81} & \underline{83.79} & \underline{82.65} \\ \hline
\textbf{Our LLM-IDS} & \textbf{90.80} & \textbf{91.25} & \textbf{90.99} & \textbf{91.06} \\ \hline
\end{tabular}
\label{tab:diagnostic_union_groupwise_5k}
\end{table}

\begin{table*}[t]
\caption{Per-class performance comparison between our LLM-IDS and PCA + Ensemble on the Train-5K setting}
\label{tab:per_class_performance}
\centering
\renewcommand{\arraystretch}{1.2}
\begin{tabular}{|c|ccc|ccc|}
\hline
\multirow{2}{*}{\textbf{Class}}
& \multicolumn{3}{c|}{\textbf{PCA + Ensemble} \cite{thien2025}}
& \multicolumn{3}{c|}{\textbf{Our LLM-IDS}} \\ \cline{2-7}
& \textbf{Precision} & \textbf{Recall} & \textbf{F1-score}
& \textbf{Precision} & \textbf{Recall} & \textbf{F1-score} \\ \hline \hline
Benign & 68.96 & \textbf{91.40} & \textbf{78.61} & \textbf{74.25} & 76.00 & 75.11 \\ \hline
DoS Attack & 59.49 & 63.18 & 61.28 & \textbf{70.06} & \textbf{76.40} & \textbf{73.09} \\ \hline
Replay & 61.97 & 44.03 & 51.48 & \textbf{72.44} & \textbf{81.75} & \textbf{76.81} \\ \hline
Evil Twin & 95.96 & 95.18 & 95.57 & \textbf{98.90} & \textbf{98.80} & \textbf{98.85} \\ \hline
FDI & 95.71 & 94.11 & 94.90 & \textbf{98.85} & \textbf{98.80} & \textbf{98.82} \\ \hline
Macro Average & 76.42 & 77.58 & 76.37 & \textbf{82.90} & \textbf{86.35} & \textbf{84.54} \\ \hline
\end{tabular}
\end{table*}

We conduct an additional analysis under different heterogeneous feature spaces, as presented in Subsection~\ref{ssec:data_prep}. Particularly, we use the 57-feature union setting, in which the feature space is constructed from the union of the attributes of the two groups, that is, the 37 features of the first group (Benign, DoS, and
Replay) and the 34 features of the second group (Evil Twin and FDI). These two groups share 14 common features and therefore yield 57 distinct features in total. Second, we introduce a schema-aware group-wise baseline, in which two separate PCA + Ensemble models are trained, one on the 37-feature first group and one on the 34-feature second group. During evaluation, samples are routed to the corresponding sub-model based on their feature schema. This setting allows each sub-model to utilize a richer original feature space and to classify a smaller subset of attack classes.

Based on the above setting, Table~\ref{tab:diagnostic_union_groupwise_5k} compares our LLM-IDS with baselines on the union feature-space setting, where Train-5K is used for training. Compared with the 14 common-feature setting in Table~\ref{tab:evaluation_results_5k}, we observe that increasing the number of features generally improves the performance of models. For example, the F1-score of RF increases from 73.36\% (Table~\ref{tab:evaluation_results_5k}) to 80.06\% (Table~\ref{tab:diagnostic_union_groupwise_5k}). More importantly, our LLM-IDS still substantially outperforms all baselines including the group-wise scheme, achieving 91.06\% F1-score. This corresponds to a performance gap of 8.41 percentage points in F1-score over the strongest baseline (group-wise). This result further confirms the effectiveness of our LLM-IDS when being fed more features over traditional ML/DL methods, even when they require different models for different reduced class spaces.

To assess the detection performance on each individual UAV attack class, including the minority classes, Table~\ref{tab:per_class_performance} reports a per-class breakdown of Precision, Recall, and F1-score, comparing the proposed LLM-IDS with the strongest baseline (PCA + Ensemble), under the Train-5K setting. The results show that LLM-IDS provides a more balanced and superior detection performance across classes. In particular, compared with PCA + Ensemble, LLM-IDS substantially improves the detection of the two most challenging classes, namely DoS Attack and Replay, whose F1-scores increase from 61.28\% to 73.09\% and from 51.48\% to 76.81\%, respectively. For the Evil Twin and FDI classes, LLM-IDS performs better than PCA + Ensemble, reaching F1-scores of 98.85\% and 98.82\% compared to 95.57\% and 94.90\%. Although PCA + Ensemble achieves a higher F1-score than LLM-IDS on the normal traffic (Benign), it does not show a better overall performance. In terms of the macro average, LLM-IDS strictly outperforms PCA + Ensemble on all three metrics, improving the macro F1-score from 76.37\% to 84.54\%, which corresponds to a significant gain of 8.17\%. This is because LLM-IDS achieves large improvements across all attack classes, while suffering a slight performance degradation on the Benign class.

To verify that the main Train-5K comparison in Table~\ref{tab:evaluation_results_5k} is statistically reliable, we repeat the Train-5K experiment five times with different random seeds and report the detection performance as mean $\pm$ standard deviation in Table~\ref{tab:evaluation_results_5k_appendix}. The small standard deviations across all metrics indicate that the performance of the proposed LLM-IDS is stable and consistent. In particular, LLM-IDS attains an F1-score of $84.54 \pm 0.88\%$, which remains clearly above the strongest baseline, PCA + Ensemble, at $77.01 \pm 1.14\%$. To further confirm that this advantage is statistically significant, we conduct statistical significance testing on the five repeated runs, comparing LLM-IDS against each baseline. The resulting $p$-values are all smaller than $0.05$, with most of them on the order of $10^{-6}$, which confirms that the performance improvements achieved by LLM-IDS over the baselines are statistically significant rather than due to random chance.

%
%
%
%

\begin{table*}[!t]
\centering
\caption{Results are reported as mean $\pm$ standard deviation on Train-5K}
\label{tab:evaluation_results_5k_appendix}
\renewcommand{\arraystretch}{1.2}
\begin{tabular}{|c|c|c|c|c|}
\hline
\textbf{Models} & \textbf{Accuracy} & \textbf{Precision} & \textbf{Recall} & \textbf{F1-score} \\ \hline \hline
CNN & 60.55 $\pm$ 1.21 & 71.55 $\pm$ 1.55 & 59.88 $\pm$ 1.66 & 57.14 $\pm$ 2.08 \\ \hline
DT & 70.47 $\pm$ 1.33 & 76.22 $\pm$ 1.18 & 77.51 $\pm$ 1.04 & 75.98 $\pm$ 1.12 \\ \hline
Autoencoder \cite{2024effective} & 68.11 $\pm$ 1.37 & 74.69 $\pm$ 0.94 & 75.25 $\pm$ 1.08 & 74.87 $\pm$ 0.98 \\ \hline
XGBoost & 69.94 $\pm$ 1.53 & 75.81 $\pm$ 1.12 & 76.99 $\pm$ 1.07 & 75.92 $\pm$ 1.20 \\ \hline
LightGBM & 70.36 $\pm$ 1.47 & 76.12 $\pm$ 1.12 & 77.29 $\pm$ 1.03 & 76.35 $\pm$ 1.14 \\ \hline
RF & 70.42 $\pm$ 1.06 & 76.24 $\pm$ 0.73 & 77.60 $\pm$ 0.73 & 75.95 $\pm$ 1.00 \\ \hline
FS + Ensemble \cite{dataset} & 71.19 $\pm$ 1.34 & 76.68 $\pm$ 1.03 & 78.02 $\pm$ 0.90 & 76.85 $\pm$ 1.09 \\ \hline
PCA + Ensemble \cite{thien2025} & \underline{71.43 $\pm$ 1.58} & \underline{77.04 $\pm$ 1.63} & \underline{78.21 $\pm$ 1.09} & \underline{77.01 $\pm$ 1.14} \\ \hline
\textbf{Our LLM-IDS} & \textbf{82.68 $\pm$ 1.15} & \textbf{82.90 $\pm$ 0.95} & \textbf{86.35 $\pm$ 1.02} & \textbf{84.54 $\pm$ 0.88} \\ \hline
\end{tabular}
\end{table*}

\subsection{Discussion}
Our experimental results demonstrate that the proposed instruction-tuning mechanism allows our LLM-IDS to achieve a higher intrusion detection performance compared to the SOTA methods and traditional ML/DL models. More interestingly, our framework demonstrates exceptional data efficiency, outperforming baselines that utilize 100\% of the training data of 32,258 samples, while relying on a small subset of only 5,000 samples, as illustrated in Table \ref{tab:evaluation_results_10k} and Table \ref{tab:sota_comparison}. The results provide empirical evidence for the research questions introduced in Section~\ref{sec:intro}. For \textbf{RQ1}, the macro-averaged Accuracy, Precision, Recall and  F1-score results show that the serialized instruction-following prompts retain useful discriminative information for UAV intrusion detection. For \textbf{RQ2}, the comparison across different training-data settings shows that our proposed LLM-IDS achieves higher detection performance while using fewer labeled samples than SOTA baselines.

\begin{table}[t]
\centering
\caption{Average per-sample inference time on the Test-10K set under the same hardware configuration}
\label{tab:inference_cost_appendix}
\renewcommand{\arraystretch}{1.2}
\begin{tabular}{|l|c|}
\hline
\textbf{Model} & \textbf{Per-sample (ms)} \\ \hline \hline
DT & 0.0117 \\ \hline
RF & 0.0154 \\ \hline
XGBoost & 0.0180 \\ \hline
LightGBM & 0.0275 \\ \hline
PCA + Ensemble~\cite{thien2025} & 0.0460 \\ \hline
FS + Ensemble~\cite{dataset} & 0.0498 \\ \hline
Autoencoder~\cite{2024effective} & 0.7086 \\ \hline
CNN & 1.0364 \\ \hline
\textbf{Our LLM-IDS} & \textbf{466} \\ \hline
\end{tabular}
\end{table}

However, such performance improvement of our LLM-IDS comes at a cost of higher inference time, as shown in Table~\ref{tab:inference_cost_appendix}. In this table, we report the average per-sample inference time of all models, measured on the Test-10K set under the same hardware configuration. It is shown that traditional ML baselines achieve sub-millisecond per-sample latency, whereas the proposed LLM-IDS incurs an average latency of approximately 466~ms due to its multi-billion-parameter LLM backbone. This issue can be addressed by a cascade deployment strategy, in which a lightweight classifier handles high-confidence traffic, while only low-confidence cases are escalated to our LLM-IDS. This design can preserve the practical latency budget of a UAV IDS while exploiting the reliability advantage of LLM-IDS exactly where it matters most. The development of an edge-friendly variant of LLM-IDS is left as future work. We plan to develop edge-friendly variants of LLM-IDS by employing model compression techniques, including post-training quantization and knowledge distillation.

\section{Conclusions}
\label{sec:conclusion}

We proposed a novel LLM-IDS framework for UAV intrusion detection that adapts LLM for tabular security data. Our LLM-IDS is constructed by transforming network traffic into instruction templates to fine-tune the Llama-2 model using the LoRA technique. Our extensive experimental results demonstrate that our proposed LLM-IDS not only outperforms a suite of traditional ML/DL models but also exhibits remarkable data efficiency, achieving higher performance while requiring much less labeled data than SOTA baselines. This confirms that the proposed framework overcomes the data dependency limitations of standard ML/DL models, successfully adapting pre-trained capabilities of LLM to tabular security tasks even with limited samples. However, as the cost for the performance improvement, our method suffers from higher inference time than conventional ML/DL baselines. Therefore, in our future work, we plan to extend this work to practical low-cost edge devices, by applying advanced DL techniques such as post-training quantization and knowledge distillation. We also note that the performance of LLM-IDS depends on careful tuning of fine-tuning hyperparameters. In addition, we plan to evaluate the robustness of LLM-IDS against prompt injection attacks, and to extend our evaluation to additional real-world UAV traffic datasets as they become publicly available.


\vspace{0.3cm}


\appendices
\section{Token counts of different prompt strategies}
\label{app:token_counts}
Table~\ref{tab:token_count_appendix} reports the exact number of tokens of the serialized prompts under different few-shot strategies. All token counts are computed using the native Llama-2 tokenizer, so that the reported lengths exactly match the number of tokens consumed during fine-tuning. The maximum sequence length during LoRA fine-tuning is set to 2{,}048 tokens. This table shows that the zero-shot and one-shot prompts remain within this limit, whereas the two-shot and three-shot prompts exceed it, reaching 2{,}701 and 3{,}627 tokens, respectively. This explains the performance degradation observed for two-shot and three-shot configurations in Table~\ref{tab:llm_ids_zero_few_shot}, as their prompts are truncated and lose part of the input information. This observation motivates our choice of the one-shot strategy for the proposed LLM-IDS.
 
\begin{table}[ht]
\centering
\caption{Token counts of prompts under different shot strategies}
\label{tab:token_count_appendix}
\renewcommand{\arraystretch}{1.2}
\begin{tabular}{|c|c|}
\hline
\textbf{Prompt Strategy} & \textbf{Token Count} \\ \hline \hline
Zero-shot & 853 \\ \hline
One-shot & 1{,}803 \\ \hline
Two-shot & 2{,}701 \\ \hline
Three-shot & 3{,}627 \\ \hline
\end{tabular}
\end{table}
 
\section*{Declarations}
\textbf{Competing interests} The authors declare no competing interests.
 
\textbf{Ethics approval} Not Applicable.
 
\textbf{Consent to participate} Not Applicable.
 
\textbf{Consent to publish} Not Applicable.

\textbf{Data availability} The UAV-ID dataset is available at github.com/uamughal/UAVs-Dataset-Under-Normal-and-Cyberattacks or via IEEE DataPort at doi.org/10.21227/6f22-py65.
 
\textbf{Funding} The work of Thien Van Luong was supported by National Economics University under grant number NEU1-2025.02. The work of Thien Van Luong was also supported by Vietnam National Foundation for Science and Technology Development (NAFOSTED) under grant number 102.05-2025.57.
 
\bibliographystyle{IEEEtran}
\phantomsection\addcontentsline{toc}{section}{\refname}\bibliography{Ref}

@article{hu2022lora,
  title={{Lora: Low-rank} adaptation of large language models.},
  author={Hu, Edward J and Shen, Yelong and Wallis, Phillip and Allen-Zhu, Zeyuan and Li, Yuanzhi and Wang, Shean and Wang, Lu and Chen, Weizhu and others},
  journal={ICLR},
  volume={1},
  number={2},
  pages={3},
  year={2022}
}

@misc{yong2023mistral7bparameter,
      title={Mistral 7B}, 
      author={Albert Q. Jiang and Alexandre Sablayrolles and Arthur Mensch and Chris Bamford},
      year={2023},
      eprint={2310.06825},
      archivePrefix={arXiv},
      primaryClass={cs.CL},
      url={https://arxiv.org/abs/2310.06825}, 
}

@misc{openai2024gpt4,
      title={{GPT-4} Technical Report}, 
      author={OpenAI and Josh Achiam and Steven Adler and Sandhini Agarwal and et.al},
      year={2024},
      eprint={2303.08774},
      archivePrefix={arXiv},
      primaryClass={cs.CL},
}

@article{qwen,
  title={{Qwen2} Technical Report},
  author={Yang, An and Yang, Baosong and Hui, Binyuan and Zheng, Bo and Yu, Bowen and Zhou, Chang and others},
  journal={arXiv preprint arXiv:2407.10671},
  year={2024}
}

@article{gemma2,
  title={{Gemma} 2: Improving Open Language Models at a Practical Size},
  author={Team, Gemma and Riquelme, Carlos and Puigcerver, Joan and Mustafa, Basil and Neumann, Maxim and others},
  journal={arXiv:2408.00118},
  year={2024}
}

@misc{deepseek,
      title={DeepSeek-R1: Incentivizing Reasoning Capability in LLMs via Reinforcement Learning}, 
      author={DeepSeek-AI and Daya Guo and Dejian Yang and Haowei Zhang and Junxiao Song},
      year={2025},
      eprint={2501.12948},
      archivePrefix={arXiv},
      primaryClass={cs.CL},
      url={https://arxiv.org/abs/2501.12948}, 
}

@misc{llama2,
      title={Llama 2: Open Foundation and Fine-Tuned Chat Models}, 
      author={Hugo Touvron and Louis Martin and Kevin Stone and Peter Albert and Amjad Almahairi},
      year={2023},
      eprint={2307.09288},
      archivePrefix={arXiv},
      primaryClass={cs.CL},
      url={https://arxiv.org/abs/2307.09288}, 
}

@INPROCEEDINGS{MoustafaNB15,
  author={Moustafa, Nour and Slay, Jill},
  booktitle={MilCIS 2015}, 
  title={{UNSW-NB15}: a comprehensive data set for network intrusion detection systems}, 
  year={2015},
  volume={},
  number={},
  pages={1-6},
  doi={10.1109/MilCIS.2015.7348942}}

@misc{loshchilov2019,
      title={Decoupled Weight Decay Regularization}, 
      author={Ilya Loshchilov and Frank Hutter},
      year={2019},
      eprint={1711.05101},
      archivePrefix={arXiv},
      primaryClass={cs.LG},
      url={https://arxiv.org/abs/1711.05101}, 
}

@article{shannon1948,
  title={A mathematical theory of communication},
  author={Shannon, Claude E.},
  journal={BSTJ},
  volume={27},
  number={3},
  pages={379--423},
  year={1948},
  publisher={Nokia Bell Labs}
}

@article{breiman1984,
author = {Loh, Wei-Yin},
year = {2011},
month = {01},
pages = {14 - 23},
title = {Classification and Regression Trees},
volume = {1},
journal = {Wiley Interdiscip. Rev.: Data Min. Knowl. Discov.},
doi = {10.1002/widm.8}
}

@article{breiman2001,
author = {Breiman, Leo},
title = {Random Forests},
year = {2001},
issue_date = {October 1 2001},
volume = {45},
number = {1},
issn = {0885-6125},
doi = {10.1023/A:1010933404324},
journal = {Mach. Learn.},
numpages = {28},
}

@ARTICLE{lecun1998gradient,
  author={Lecun, Y. and Bottou, L. and Bengio, Y. and Haffner, P.},
  journal={Proc. IEEE.}, 
  title={Gradient-based learning applied to document recognition}, 
  year={1998},
  volume={86},
  number={11},
  pages={2278-2324},
  doi={10.1109/5.726791}}

@article{al-turjman2020uavs,
title = {{UAVs} assessment in software-defined {IoT} networks: {An} overview},
journal = {Computer Communications},
volume = {150},
pages = {519-536},
year = {2020},
issn = {0140-3664},
doi = {https://doi.org/10.1016/j.comcom.2019.12.004},
author = {Fadi Al-Turjman and Mohammad Abujubbeh and Arman Malekloo and Leonardo Mostarda},
}

@article{pajares2015overview,
author = {Pajares, Gonzalo},
year = {2015},
month = {04},
pages = {281-330},
title = {Overview and Current Status of Remote Sensing Applications Based on {{UAVs}}},
volume = {81},
journal = {PE\&RS},
doi = {10.14358/PERS.81.4.281}
}

@article{condomines2019network,
title = {Network intrusion detection system for {UAV} ad-hoc communication: From methodology design to real test validation},
journal = {Ad Hoc Networks},
volume = {90},
pages = {101759},
year = {2019},
issn = {1570-8705},
doi = {https://doi.org/10.1016/j.adhoc.2018.09.004},
author = {Jean-Philippe Condomines and Ruohao Zhang and Nicolas Larrieu},
}

@article{ngo2023ml,
author = {Ngo, Vu-Duc and Vuong, Cuong and Luong, Thien and Tran, Hung},
year = {2023},
month = {07},
pages = {1-15},
title = {Machine learning-based intrusion detection: feature selection versus feature extraction},
volume = {27},
journal = {Cluster Computing},
doi = {10.1007/s10586-023-04089-5}
}

@article{dataset,
author = {Hassler, Samuel and Mughal, Umair and Ismail, Muhammad},
year = {2023},
month = {01},
pages = {1-12},
title = {Cyber-Physical Intrusion Detection System for Unmanned Aerial Vehicles},
volume = {PP},
journal = {IEEE Trans. Intell. Transp. Syst.},
doi = {10.1109/TITS.2023.3339728}
}

@article{thien2025,
author = {Luong, Thien and Pham, Van-Cuong and Le, Thi and Tran, Xuan-Nam},
year = {2025},
month = {05},
pages = {},
title = {Robust intrusion detection for unmanned aerial vehicles: a {PCA-based} feature extraction and ensemble learning approach},
volume = {28},
journal = {Cluster Computing},
doi = {10.1007/s10586-025-05461-3}
}

@article{biermann2001comparison,
title = {A comparison of Intrusion Detection systems},
journal = {Comput. Secur.},
volume = {20},
number = {8},
pages = {676-683},
year = {2001},
issn = {0167-4048},
author = {E Biermann and E Cloete and L.M Venter},
}

@InProceedings{sharma2021ml,
author="Sharma, Mrinal
and Kumar, C. R. S.",
title="Machine Learning-Based Smart Surveillance and Intrusion Detection System for National Geographic Borders",
booktitle="Artificial Intelligence and Technologies",
year="2022",
pages="165--176",
isbn="978-981-16-6448-9"
}

@article{xu2024llm,
author = {Xu, Hanxiang and Wang, Shenao and Li, Ningke and Wang, Kailong and Zhao},
title = {Large Language Models for Cyber Security: A Systematic Literature Review},
year = {2025},
publisher = {Association for Computing Machinery},
issn = {1049-331X},
doi = {10.1145/3769676},
journal = {ACM Trans. Softw. Eng. Methodol.},
month = sep,
}

@INPROCEEDINGS{Tavallaee2009,
  author={Tavallaee, Mahbod and Bagheri, Ebrahim and Lu, Wei and Ghorbani, Ali A.},
  booktitle={CISDA 2009}, 
  title={A detailed analysis of the {KDD CUP 99} data set}, 
  year={2009},
  volume={},
  number={},
  pages={1-6},
  doi={10.1109/CISDA.2009.5356528}}

@article{LDhanabal2015ASO,
author = {L.Dhanabal and Dr. S. P. Shantharajah},
year = {2015},
title = {A Study on {NSL-KDD} Dataset for Intrusion Detection System Based on Classification Algorithms},
journal = { Int. J. Adv. Res. Comput. Commun. Eng.},
}

@ARTICLE{ElsayedInSDN,
  author={Elsayed, Mahmoud Said and Le-Khac, Nhien-An and Jurcut, Anca D.},
  journal={IEEE Access}, 
  title={{InSDN}: A Novel {SDN} Intrusion Dataset}, 
  year={2020},
  volume={8},
  number={},
  pages={165263-165284},
  doi={10.1109/ACCESS.2020.3022633}}

@article{Panigrahi2018,
author = {Panigrahi, Ranjit and Borah, Samarjeet},
year = {2018},
month = {01},
pages = {479-482},
title = {A detailed analysis of {CICIDS2017} dataset for designing Intrusion Detection Systems},
volume = {7},
journal = {Int. j. eng. technol.}
}

@inproceedings{sharafaldin2018,
  title={Toward Generating a New Intrusion Detection Dataset and Intrusion Traffic Characterization},
  author={Iman Sharafaldin and Arash Habibi Lashkari and Ali A. Ghorbani},
  booktitle={ICISSP},
  year={2018},
}

@article{sedjelmaci2017,
  title={Intrusion detection and ejection framework against lethal attacks in {UAV-aided} networks: A Bayesian game-theoretic methodology},
  author={Sedjelmaci, H. and Senouci, S.M. and Ansari, N.},
  journal={IEEE T-ITS},
  volume={18},
  number={5},
  pages={1143--1153},
  year={2017}
}

@article{KHAN2019105650,
title = {Unsupervised anomaly detection in unmanned aerial vehicles},
journal = {Appl. Soft Comput.},
volume = {83},
pages = {105650},
year = {2019},
issn = {1568-4946},
doi = {https://doi.org/10.1016/j.asoc.2019.105650},
author = {Samir Khan and Chun Fui Liew and Takehisa Yairi and Richard McWilliam},
}

@INPROCEEDINGS{Agyapong2021,
  author={Agyapong, Richmond Asiedu and Nabil, Mahmoud and Nuhu, Abdul-Rauf and Rasul},
  booktitle={IEEE SSCI 2021}, 
  title={Efficient Detection of {GPS} Spoofing Attacks on Unmanned Aerial Vehicles Using Deep Learning}, 
  year={2021},
  volume={},
  number={},
  pages={01-08},
  doi={10.1109/SSCI50451.2021.9659972}}

@article{WHELAN2022,
title = {Artificial intelligence for intrusion detection systems in {Unmanned Aerial Vehicles}},
journal = {Comput. Electr. Eng.},
volume = {99},
pages = {107784},
year = {2022},
issn = {0045-7906},
doi = {https://doi.org/10.1016/j.compeleceng.2022.107784},
author = {Jason Whelan and Abdulaziz Almehmadi and Khalil El-Khatib}
}

@inproceedings{Whelan2020,
author = {Whelan, Jason and Sangarapillai, Thanigajan and Minawi, Omar and Almehmadi},
title = {Novelty-based Intrusion Detection of Sensor Attacks on {Unmanned Aerial Vehicles}},
year = {2020},
isbn = {9781450381208},
doi = {10.1145/3416013.3426446},
booktitle = {Q2SWinet 2020},
pages = {23-28},
numpages = {6},
}

@ARTICLE{Alipour2020,
  author={Alipour-Fanid, Amir and Dabaghchian, Monireh and Wang, Ning and Wang, Pu and Zhao, Liang and Zeng, Kai},
  journal={IEEE Trans. Inf. Forensics Secur.}, 
  title={Machine Learning-Based Delay-Aware {UAV} Detection and Operation Mode Identification Over Encrypted {Wi-Fi} Traffic}, 
  year={2020},
  volume={15},
  number={},
  pages={2346-2360},
  doi={10.1109/TIFS.2019.2959899}}

@inproceedings{bouhamed2021,
  title={Lightweight {IDS for UAV} networks: A periodic deep reinforcement learning-based approach},
  author={Bouhamed, O. and Bouachir, O. and Aloqaily, M. and Ridhawi, I. A.},
  booktitle={IFIP/IEEE IM},
  pages={1032--1037},
  year={2021}
}

@INPROCEEDINGS{Ihekoronye2022,
  author={Ihekoronye, Vivian Ukamaka and Ajakwe, Simeon Okechukwu and Kim},
  booktitle={13th ICTC 2022}, 
  title={Cyber Edge Intelligent Intrusion Detection Framework For {UAV} Network Based on Random Forest Algorithm},
  year=2022,
  volume={},
  number={},
  pages={1242-1247},
  doi={10.1109/ICTC55196.2022.9952400}}

@article{han2023,
  title={Hierarchical {LSTM-based} network intrusion detection system using hybrid classification},
  author={Han, J. and Pak, W.},
  journal={Applied Sciences},
  volume={13},
  number={5},
  pages={3089},
  year={2023}
}

@article{kou2022,
  title={An intrusion detection model for drone communication network in {SDN} environment},
  author={Kou, L. and Ding, S. and Wu, T. and Dong, W. and Yin, Y.},
  journal={Drones},
  volume={6},
  number={11},
  pages={342},
  year={2022}
}

@inproceedings{Naik2024,
 author = {Naik, Hemal and Yang, Junran and Das, Dipin and Crofoot, Margaret C},
 booktitle = {Adv. Neural Inf. Process. Syst.},
 pages = {81992--82009},
 title = {{BuckTales}: A {multi-UAV} dataset for multi-object tracking and re-identification of wild antelopes},
 volume = {37},
 year = {2024}
}

@inproceedings{2024effective,
 author = {Tuan-Cuong Vuong and Cong Chi Nguyen and Van-Cuong Pham and Xuan-Nam Tran and Thien Van Luong},
 booktitle = {NOLTA 2024},
 year=2024,
 title = {Effective Intrusion Detection for {UAV} Communications using Autoencoder-based Feature Extraction and Machine Learning Approach},
}

@ARTICLE{He2023,
  author={He, Xiaoqiang and Chen, Qianbin and Tang, Lun and Wang, Weili and Liu, Tong},
  journal={IEEE Internet Things J.}, 
  title={{CGAN-Based} Collaborative Intrusion Detection for UAV Networks: A Blockchain-Empowered Distributed Federated Learning Approach}, 
  year={2023},
  volume={10},
  number={1},
  pages={120-132},
  doi={10.1109/JIOT.2022.3200121}}

@ARTICLE{Cengiz2024,
  author={Cengiz, Korhan and Lipsa, Swati and Dash, Ranjan Kumar and Ivkovic, Nikola and Konecki, Mario},
  journal={IEEE Access}, 
  title={A Novel Intrusion Detection System Based on {Artificial Neural Network and Genetic Algorithm} With a New Dimensionality Reduction Technique for {UAV} Communication}, 
  year={2024},
  volume={12},
  number={},
  pages={4925-4937},
  doi={10.1109/ACCESS.2024.3349469}}

@INPROCEEDINGS{Amer2024,
  author={Amer, Eslam and Elboghdadly, Tamer},
  booktitle={MIUCC 2024}, 
  title={Evaluating Machine Learning Techniques for {ICS} Security: Insights from Dataset Limitations and Classifier Performance}, 
  volume={},
  year=2024,
  number={},
  pages={368-373},
  doi={10.1109/MIUCC62295.2024.10783517}}

@ARTICLE{Zheng2024,
  author={Zheng, Tao and Qiu, Yunxiang and Zheng, Yundan and Wang, Qixu and Chen, Xingshu},
  journal={IEEE Internet Things J.}, 
  title={Enhancing {TinyML-Based} Container Escape Detectors With Systemcall Semantic Association in {UAVs} Networks}, 
  year={2024},
  volume={11},
  number={12},
  pages={21158-21169},
  doi={10.1109/JIOT.2024.3361452}}

@article{LIU2024,
title = {{SeMalBERT: Semantic-based} malware detection with bidirectional encoder representations from transformers},
journal = {J. Inf. Secur. Appl.},
volume = {80},
pages = {103690},
year = {2024},
issn = {2214-2126},
doi = {https://doi.org/10.1016/j.jisa.2023.103690},
author = {Junming Liu and Yuntao Zhao and Yongxin Feng and Yutao Hu and Xiangyu Ma},
}

@INPROCEEDINGS{Omar2023,
  author={Omar, Marwan and Shiaeles, Stavros},
  booktitle={IEEE CSR 2023}, 
  title={{VulDetect:} A novel technique for detecting software vulnerabilities using Language Models}, 
  volume={},
  year=2023,
  number={},
  pages={105-110},
  doi={10.1109/CSR57506.2023.10224924}}

@article{Maatouk2023,
  title={Large Language Models for Telecom: Forthcoming Impact on the Industry},
  author={Ali Maatouk and Nicola Piovesan and Fadhel Ayed and Antonio De Domenico and Merouane Debbah},
  journal={IEEE Commun. Mag.},
  year={2023},
  volume={63},
  pages={62-68},
}

@inproceedings{Piggott2024,
author = {Piggott, Brett and Patil, Siddhant and Feng, Guohuan and Odat, Ibrahim and Mukherjee},
title = {{Net-GPT}: A {LLM}-Empowered Man-in-the-Middle Chatbot for Unmanned Aerial Vehicle},
isbn = {9798400701238},
year=2024,
doi = {10.1145/3583740.3626809},
booktitle = {SEC 2024},
pages = {287-293},
numpages = {7},
}

@article{Ma2025,
  title={An IoT intrusion detection framework based on feature selection and large language models fine-tuning},
  author={Ma, Huan and Zhang, Wan and Zhang, Dalong and Chen, Baozhan},
  journal={Scientific Reports},
  volume={15},
  pages={21158},
  year={2025},
  publisher={Nature Publishing Group},
  doi={10.1038/s41598-025-08905-3},
}

@article{chinnasamy2025,
  title={{An explainable intrusion detection system using novel Indian millipede optimization and WGAN-GP with a dynamic attention-based ensemble model}},
  author={Chinnasamy, Ramya and Subramanian, Malliga},
  journal={PeerJ Computer Science},
  volume={11},
  pages={e3278},
  year={2025},
  publisher={PeerJ Inc.},
  doi={10.7717/peerj-cs.3278},
}

@inproceedings{ke2017lightgbm,
 author = {Ke, Guolin and Meng, Qi and Finley, Thomas and Wang, Taifeng and Chen, Wei and Ma, Weidong and Ye, Qiwei and Liu, Tie-Yan},
 booktitle = {NeurIPS},
 pages = {},
 publisher = {Curran Associates, Inc.},
 title = {LightGBM: A Highly Efficient Gradient Boosting Decision Tree},
 volume = {30},
 year = {2017}
}

@inproceedings{chen2016xgboost,
author = {Chen, Tianqi and Guestrin, Carlos},
title = {XGBoost: A Scalable Tree Boosting System},
year = {2016},
publisher = {Association for Computing Machinery},
address = {New York, NY, USA},
doi = {10.1145/2939672.2939785},
booktitle = {KDD '16},
pages = {785-794},
numpages = {10},
location = {San Francisco, California, USA},
}

\end{document}